\documentclass[twocolumn,aps,prb,longbibliography,floatfix,amsmath,amssymb,superscriptaddress]{revtex4-2}
\usepackage{amsmath}

\makeatletter
\def\@bibdataout@aps{%
\immediate\write\@bibdataout{%
@CONTROL{%
apsrev41Control%
\longbibliography@sw{%
    ,author="08",editor="1",pages="1",title="0",year="1"%
    }{%
    ,author="08",editor="1",pages="1",title="",year="1"%
    }%
  }%
}%
\if@filesw \immediate \write \@auxout {\string \citation {apsrev41Control}}\fi
}
\makeatother
\usepackage{graphicx}% Include figure files
\usepackage{dcolumn}% Align table columns on decimal point
\usepackage{bm}% bold math
\usepackage{multirow}

\usepackage{amssymb}
\usepackage{amsmath}
\usepackage{graphicx}
\usepackage{xcolor}
\usepackage[colorlinks,citecolor=blue,linkcolor=blue,urlcolor=blue]{hyperref}

\makeatletter

\begin{document}
\title{Driven Critical Dynamics of Localizable Entanglement in Measurement-Induced Phase Transitions}
\author{Wantao Wang}
\email{12647019@mail.sustech.edu.cn}
\affiliation{Department of Physics, Southern University of Science and Technology, Shenzhen, China}
\affiliation{Pengcheng Laboratory, Shenzhen 518055, China}
\affiliation{Quantum Science Center of Guangdong-Hong Kong-Macao Greater Bay Area, Shenzhen 518045, China}

\author{Jiaqiang Li}
\affiliation{Guangdong Provincial Key Laboratory of Magnetoelectric Physics and Devices, Sun Yat-Sen University, Guangzhou 510275, China}
\affiliation{School of Physics, Sun Yat-Sen University, Guangzhou 510275, China}

\author{Youpeng Zhong}
\email{zhongyp@sustech.edu.cn}
\affiliation{Department of Physics, Southern University of Science and Technology, Shenzhen, China}

\author{Liang-Jun Zhai}
\email{zhailiangjun@jsut.edu.cn}
\affiliation{The School of Mathematics and Physics, Jiangsu University of Technology, Changzhou 213001, China}

\author{Shenggen Zheng}
\email{zhengshenggen@quantumsc.cn}
\affiliation{Quantum Science Center of Guangdong-Hong Kong-Macao Greater Bay Area, Shenzhen 518045, China}
\date{\today}

\begin{abstract}
Localizable entanglement (LE) quantifies the maximal average entanglement that can be concentrated between two selected degrees of freedom by local measurements on the remainder of a many-body system, providing an operational probe of long-range entanglement in measurement-induced phase transitions (MIPTs). We investigate the finite-rate critical dynamics of LE in $(1+1)$-dimensional monitored random Clifford circuits. Starting from the area-law phase, the LE correlation length obeys finite-time scaling (FTS) throughout the critical regime and, at criticality, exhibits the rate dependence predicted for the Kibble--Zurek (KZ) freeze-out length. In the volume-law phase, by contrast, the long-distance plateau of LE renders an exponential correlation length nonintrinsic. We therefore characterize long-range LE by its maximal normalized spatial extent, denoted by the LE connectivity. We find that the connectivity obeys FTS for drives starting from either side of the transition, while displaying strongly initial-state-dependent scaling functions and rate responses. Although the volume-law-side dynamics can phenomenologically resemble an adiabatic--impulse crossover, the connectivity is a bounded, dimensionless extremal observable and cannot be directly identified with the KZ freeze-out length. Finally, we show that reference-qubit LE and a normalized two-reference-qubit concurrence obey the same FTS variables and provide complementary probes of quantum-information survival and purification. These results establish a unified dynamic-scaling framework for operational long-range entanglement across driven MIPTs.
\end{abstract}
\maketitle
%%%%%%%%%%%%%%%%%%%%%%%%%%%%%%%%%%%%%%%%%%%%%%%%%%%%

\section{INTRODUCTION}
\label{sec:intro}
Measurement-induced phase transitions (MIPTs) constitute a paradigmatic class of nonequilibrium entanglement transitions in monitored quantum many-body systems. In hybrid quantum circuits, unitary dynamics continuously generates and spreads many-body entanglement, whereas local measurements extract information and suppress entanglement growth. Their competition gives rise to a volume-law entangled phase at weak measurement and an area-law phase at strong measurement, separated by a continuous critical point
\citep{li2018,skinner2019,li2019,chan2019,szyniszewski2019}.
Subsequent work has explored different circuit architectures, spatial dimensions, and universality classes, together with statistical-mechanical and field-theoretical descriptions of the transition
\citep{bao2020,jian2020,zabalo2020,iaconis2020,turkeshi2020,nahum2021}.
These studies have further been extended to monitored systems with symmetries and topology, as well as to free-fermion and open or decohering settings
\citep{sierant2022a,sierant2022b,lavasani2021,ippoliti2021,sharma2022,
buchhold2021,poboiko2024}.
A variety of entanglement diagnostics, measurement-feedback protocols, gate-set dependences, and tensor-network and numerical formulations have also been investigated
\citep{lee2023,murciano2023,ashida2024,su2024,sang2021,sang2021b,
weinstein2022,iadecola2023,manna2024,cecile2024}.
Together, these developments have revealed close connections between MIPTs, statistical-mechanical mappings, quantum error correction, and the retention of quantum information
\citep{vasseur2019,gullans2020a,gullans2020b,choi2020,li2024,fisher2023}.
MIPTs have also been explored experimentally in trapped-ion and superconducting quantum processors
\citep{noel2022,koh2023,hoke2023}.
Because the critical properties reside in quantum trajectories conditioned on measurement records, their experimental detection can incur substantial postselection and sampling overhead. This difficulty has motivated postselection-avoiding probes based on fluctuations and correlations, auxiliary degrees of freedom, machine learning, and classical decoding
\citep{dehghani2023,moghaddam2023,garratt2024,mcginley2024,feng2026}.

Localizable entanglement (LE) provides an operationally motivated entanglement observable for characterizing MIPTs. It quantifies the maximal average entanglement that can be concentrated between two selected sites by performing local measurements on the remaining degrees of freedom
\citep{verstraete2004a,verstraete2004b,popp2005}.
LE therefore probes long-range accessible entanglement in a many-body state and is closely related to quantum criticality and quantum teleportation
\citep{amico2008,barasinski2018,bao2024}.
For stabilizer and graph states, LE can be efficiently characterized using the stabilizer--graph-state correspondence, local Clifford transformations, and graph connectivity
\citep{vandenest2004,hein2004,fattal2004,dahlberg2020a,dahlberg2020b,zhang2026}.
Recent work has shown that, in monitored Clifford circuits, the spatial correlations of LE, its maximal long-range connectivity, and reference-qubit constructions provide effective probes of the steady-state MIPT and of quantum-information retention
\citep{manna2026}.
These results naturally motivate the study of LE away from the steady-state limit.

When a continuous transition is crossed at a finite rate, critical slowing down prevents the system from following the instantaneous steady state arbitrarily close to criticality and generates characteristic time and length scales set by the driving rate. Such universal dynamics is commonly described by the Kibble--Zurek (KZ) mechanism and finite-time scaling (FTS)
\citep{kibble1976,zurek1985,dziarmaga2005,dziarmaga2010,
polkovnikov2011,zhong2005,huang2014,huang2016}.
For MIPTs, finite-rate driving has likewise been shown to exhibit universal dynamic scaling, while depending strongly on the initial state and driving direction. In particular, for entanglement entropy, driving from the area-law phase is compatible with the conventional KZ adiabatic--impulse scenario, whereas driving from the volume-law phase violates that scenario even though a more general FTS form remains valid
\citep{wang2026_}.
This raises a natural question: What universal nonequilibrium scaling laws govern LE and its associated observables during a finite-rate passage through an MIPT, and to what extent do the conventional KZ mechanism and the more general FTS framework remain applicable? A further question is whether the long-range information contained in LE can be converted into few-body entanglement signals that are more directly accessible experimentally.

To address these questions, we study the finite-rate critical dynamics of LE in a $(1+1)$-dimensional monitored random Clifford circuit. For driving from an area-law steady state, we find that the LE correlation length obeys FTS throughout the critical regime and, at the critical point, follows the KZ power law $\xi\propto V^{-1/r}$. In the volume-law phase, however, the long-distance plateau of LE prevents the conventional exponential correlation length from defining a finite intrinsic scale. We therefore characterize the spatial extent of long-range LE by the maximal normalized distance over which LE remains nonzero, which we refer to as the LE connectivity. For drives starting from either the area-law or volume-law side, the connectivity obeys FTS, but its critical rate response differs qualitatively from that of the correlation length. Starting from the area-law phase, the critical connectivity is approximately linear in $\ln(VL^r)$ over the scaling window studied here, with its rate and size dependences described by the same scaling function. Starting from the volume-law phase, the critical connectivity instead exhibits two approximate logarithmic regimes with different slopes. Although the volume-law-side evolution can phenomenologically resemble an adiabatic--impulse crossover, the connectivity is a bounded, dimensionless extremal observable and should not be identified directly with the KZ freeze-out length. Finally, we show that reference-qubit LE and a normalized two-reference-qubit concurrence also obey FTS, providing complementary probes of reference-information survival and purification. Our results demonstrate that the universal driving scales underlying KZ/FTS dynamics also organize operational forms of long-range localizable entanglement.

\begin{figure}[tbp]
\centering
\includegraphics[width=\linewidth,clip]{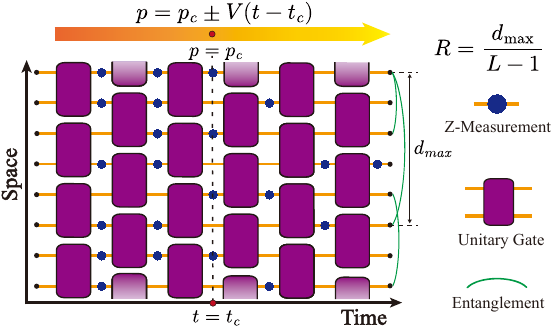}
\caption{
\textbf{Schematic of the driven critical dynamics of localizable entanglement.}
Purple rectangles represent two-qubit unitary gates, blue circles denote projective measurements in the $Z$ basis, and green curves indicate qubit pairs with nonzero LE. The LE connectivity is defined as
$R=d_{\max}/(L-1)$, where
$d_{\max}=\max_{i,j:\mathrm{LE}_{ij}>0}|i-j|$
is the largest separation between two qubits with nonzero localizable entanglement. The orange arrow indicates a finite-rate drive in which the measurement probability varies linearly as
$p(t)=p_c\pm V(t-t_c)$ and crosses the MIPT at $t=t_c$. The plus and minus signs correspond, respectively, to increasing and decreasing measurement probability.
}
\label{fig:illu}
\end{figure}

The remainder of the paper is organized as follows. In Sec.~\ref{sec:model}, we introduce the circuit model, the LE observables, and their steady-state properties. In Sec.~\ref{sec:uni_scaling}, we formulate the finite-rate scaling theory. Sections~\ref{sec:driven_area} and \ref{sec:driven_volume} discuss the driven dynamics starting from the area-law and volume-law steady states, respectively, including the connectivity and reference-qubit probes. We discuss the physical implications and possible experimental extensions in Sec.~\ref{sec:discussion} and summarize our results in Sec.~\ref{sec:summary}.

%%%%%%%%%%%%%%%%%%%%%%%%%%%%%%%%%%%%%%%%%%%%%%%%%%%%%%%%%%%%%%%%%%%%

\section{Model and Steady-State Benchmarks}
\label{sec:model}

We consider a $(1+1)$-dimensional monitored random Clifford brick-wall circuit of $L$ qubits with open boundary conditions, as illustrated in Fig.~\ref{fig:illu}. Following the time convention associated with the critical parameters used below, one unit of time consists of two evolution steps. In each step, a layer of independent random two-qubit Clifford gates acts on one set of nonoverlapping bonds, with odd and even bonds alternating between successive steps, followed by a layer of local measurements. Each qubit is independently subjected to a projective measurement in the $Z$ basis with probability $p$, and the measurement outcomes are sampled according to the Born rule.

The steady-state entanglement entropy obeys a volume law for $p<p_c$ and an area law for $p>p_c$. We use the critical parameters
$p_c=0.15995(10)$,
$\nu=1.260(15)$,
and $z=1$
reported in Ref.~\cite{sierant2022a}, and define
\begin{equation}
g=p-p_c.
\end{equation}

For a pure quantum trajectory, the localizable entanglement between qubits $i$ and $j$ is defined as
\begin{equation}
\mathrm{LE}_{ij}
=
\max_{\mathcal M}
\sum_s p_s
S\!\left(\rho_i^{(s)}\right),
\label{eq:LE_def}
\end{equation}
where $\mathcal M$ denotes a local-measurement protocol on all remaining qubits, $s$ labels the measurement outcome with probability $p_s$, and $\rho_i^{(s)}$ is the reduced state of qubit $i$ in the resulting conditional two-qubit pure state. Here
$S(\rho)=-\operatorname{Tr}(\rho\log_2\rho)$
\cite{verstraete2004a,popp2005}.
Thus, $\mathrm{LE}_{ij}$ quantifies the entanglement that can be concentrated between a selected pair of qubits by local measurements on the rest of the system.

For stabilizer states, the LE is binary. In a graph-state representation, two qubits belonging to the same connected component can be localized into a Bell pair by appropriate local Clifford operations and single-qubit Pauli measurements, giving $\mathrm{LE}_{ij}=1$, whereas qubits belonging to different connected components have $\mathrm{LE}_{ij}=0$
\cite{vandenest2004,hein2004,manna2026}.

To characterize the spatial decay of LE, we define the LE correlation function
\begin{equation}
C_{\rm LE}(\ell)
=
\frac{1}{L-\ell}
\sum_{i=1}^{L-\ell}
\mathrm{LE}_{i,i+\ell},
\label{eq:CLE_xi_def}
\end{equation}
where $\ell$ is the separation in lattice spacings. After averaging over circuit realizations and measurement trajectories, an LE correlation length $\xi$ is extracted, whenever a resolvable exponential regime exists, from
\begin{equation}
\left\langle C_{\rm LE}(\ell)\right\rangle
\propto e^{-\ell/\xi}.
\end{equation}
This correlation length is well defined in the area-law phase, where LE decays exponentially with distance
\cite{manna2026}.

To characterize the maximal spatial range of nonzero LE, we define the LE connectivity
\begin{equation}
R=\frac{d_{\max}}{L-1},
\qquad
d_{\max}
=
\max_{i<j:\,\mathrm{LE}_{ij}>0}|i-j|.
\label{eq:Rdef}
\end{equation}
If no pair of qubits has a nonzero LE, we set $R=0$. Unless otherwise stated, $R$ below denotes the corresponding trajectory- and circuit-averaged quantity. In the thermodynamic limit, $R$ vanishes in the area-law phase and remains finite in the volume-law phase
\cite{manna2026}.

\begin{figure}[tbp]
\centering
\includegraphics[width=\linewidth,clip]{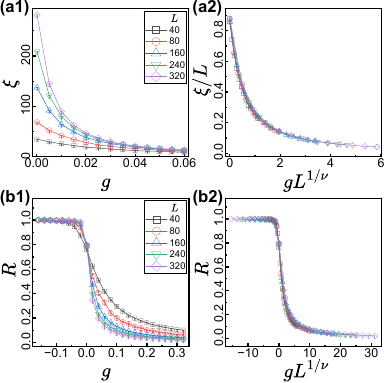}
\caption{\textbf{Steady-state finite-size scaling of the LE correlation
length and connectivity.} (a1) Correlation length $\xi$ versus
$g=p-p_c$ for different system sizes. (a2) Rescaled data,
$\xi/L$ versus $gL^{1/\nu}$. (b1) Connectivity $R$ versus $g$.
(b2) Rescaled data, $R$ versus $gL^{1/\nu}$. The scaling uses
$p_c=0.15995$ and $\nu=1.260$.}
\label{fig:steady_LE}
\end{figure}

Near criticality, the steady-state finite-size scaling forms can be written as

\begin{align}
\frac{\xi(g,L)}{L}
&=\mathcal K_0\!\left(gL^{1/\nu}\right),
\label{eq:xi_steady}\\
R(g,L)
&=\mathcal F_0\!\left(gL^{1/\nu}\right).
\label{eq:Rsteady}
\end{align}
Equation~\eqref{eq:xi_steady} applies on the area-law side, where
$\xi$ can be reliably extracted. As a benchmark for the driven dynamics
discussed below, we test these scaling forms using steady-state data
averaged over approximately $1.5\times10^4$ samples. For different
system sizes, $\xi/L$ collapses well when plotted against
$gL^{1/\nu}$ [Figs.~\ref{fig:steady_LE}(a1) and
\ref{fig:steady_LE}(a2)], while the $R$ curves cross near the critical
point and likewise collapse under the same rescaling
[Figs.~\ref{fig:steady_LE}(b1) and \ref{fig:steady_LE}(b2)].
These results support Eqs.~\eqref{eq:xi_steady} and
\eqref{eq:Rsteady}.

%%%%%%%%%%%%%%%%%%%%%%%%%%%%%%%%%%%%%%%%%%%%%%%%%%%%%%%%%%%%%%%%%%%%

\section{General Dynamic Scaling Form}
\label{sec:uni_scaling}

Near the critical point, a scale transformation with rescaling factor $b$ gives
\begin{equation}
g\to gb^{1/\nu},
\qquad
t-t_c\to(t-t_c)b^{-z},
\qquad
L\to L/b.
\label{eq:transformation2}
\end{equation}
We consider a linear drive
\begin{equation}
p(t)=p_c\pm V(t-t_c),
\label{eq:drive}
\end{equation}
where $V>0$ denotes the driving rate and $t_c$ is the time at which the system crosses the critical point. We use $V$ for the driving rate in order to reserve $R$ for the LE connectivity. Since
$g=\pm V(t-t_c)$,
the driving rate transforms as
\begin{equation}
V\to Vb^r,
\qquad
r=z+\frac{1}{\nu}.
\label{eq:transformation1}
\end{equation}

Using the length dimension of $\xi$ and the zero scaling dimension of $R$, and choosing $b=L$, we obtain the finite-size FTS forms
\cite{zhong2005,wang2026_}
\begin{align}
\frac{\xi(g,V,L)}{L}
&=
\mathcal K_1\!\left(gL^{1/\nu},VL^r\right),
\label{eq:xi_area_scaling}\\
R(g,V,L)
&=
\mathcal F_1\!\left(gL^{1/\nu},VL^r\right).
\label{eq:generalRG}
\end{align}
The first relation is used only in the regime where the LE correlation length remains well defined. The variable $gL^{1/\nu}$ measures the distance from criticality relative to the finite-size critical window, whereas
$VL^r$ compares the system size with the driving-induced length
\begin{equation}
\ell_V\sim V^{-1/r},
\end{equation}
since
$VL^r\sim(L/\ell_V)^r$.

Below we test these scaling forms for drives starting from different initial steady states and crossing the critical point in opposite directions.

%%%%%%%%%%%%%%%%%%%%%%%%%%%%%%%%%%%%%%%%%%%%%%%%%%%%%%%%%%%%%%%%%%%%

\section{Driven Dynamics from the Area-Law Phase}
\label{sec:driven_area}

We first consider finite-rate driving from an area-law steady state across the MIPT. Because the area-law phase possesses a finite LE correlation length, this protocol provides a particularly direct setting in which to test whether the spatial scale generated by finite-rate driving is governed by FTS and whether the critical LE correlation length can be identified with the KZ freeze-out length.

The correlation length characterizes the typical spatial decay of LE, but it does not fully capture the structure of rare or sparse long-range LE connections. In particular, even when the spatially averaged LE decays with distance, a small number of pairs may remain connected over distances much larger than the typical correlation length. We therefore first study the driven dynamics of $\xi$ and subsequently turn to the connectivity $R$, which probes the maximal spatial extent of nonzero LE. The two observables thus characterize complementary aspects of the buildup of long-range localizable entanglement.

%%%%%%%%%%%%%%%%%%%%%%%%%%%%%%%%%%%%%%%%%%%%%%%%%%%%

\subsection{Driven dynamics of the LE correlation length}

Driving from the area-law phase provides a direct test of the KZ freeze-out length. The initial state has a finite correlation length, which increases as the system approaches criticality but is eventually limited by the finite driving rate. Wang \textit{et al.}~\citep{wang2026_} showed that the entanglement-entropy dynamics for this driving direction is compatible with the conventional KZ adiabatic--impulse scenario. At the critical point, however, the entanglement entropy exhibits only a logarithmic dependence on the driving rate because it is not itself a lengthlike observable. The KZ length therefore enters its scaling indirectly. By contrast, the LE correlation length directly measures a spatial scale and can test the KZ power law without this intermediate mapping.

We prepare the system in an area-law steady state at $p_0=0.2$ and subsequently decrease the measurement probability. For different system sizes, the driving rates are chosen such that
$VL^r=31.68$ is fixed. Equation~\eqref{eq:xi_area_scaling} then reduces to
\begin{equation}
\frac{\xi}{L}
=
\mathcal K_2\!\left(gL^{1/\nu}\right),
\end{equation}
so that data for different sizes should be governed by the same variable
$gL^{1/\nu}$.

\begin{figure}[tbp]
\centering
\includegraphics[width=\linewidth,clip]{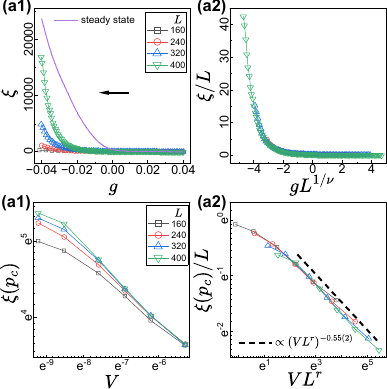}
\caption{
\textbf{Driven dynamics of the LE correlation length $\xi$ starting from an area-law steady state.}
The initial measurement probability is $p_0=0.2$, after which $p$ is decreased across the critical point.
(a1) $\xi$ as a function of $g=p-p_c$ for different system sizes at fixed $VL^r=31.68$; the arrow indicates the driving direction. The purple solid curve shows the corresponding steady-state result for $L=400$.
(a2) Data rescaled by $gL^{1/\nu}$ and $\xi/L$.
When a single-exponential form no longer provides a well-resolved intrinsic correlation length, the corresponding fit-derived quantity is denoted by $\xi_{\rm fit}$.
(b1) Critical correlation length as a function of the driving rate $V$.
(b2) Critical-point data rescaled by $VL^r$ and $\xi/L$.
The dashed line is a power-law fit to the $L=400$ data over the indicated scaling window,
$\xi/L\propto(VL^r)^{-0.55(2)}$,
consistent with the KZ prediction
$-1/r=-0.558(3)$. Both axes in (b1) and (b2) are logarithmic.
}
\label{fig:xi_area}
\end{figure}

Figure~\ref{fig:xi_area}(a1) shows the evolution of $\xi$ as a function of
$g=p-p_c$. At the beginning of the drive, $\xi$ is small and the dynamic curves approximately follow the corresponding steady-state behavior. As the system approaches criticality, $\xi$ grows rapidly and eventually departs from the instantaneous steady-state result. After rescaling the axes as $gL^{1/\nu}$ and $\xi/L$, data for different system sizes collapse well within the critical region
[Fig.~\ref{fig:xi_area}(a2)],
confirming the FTS form in Eq.~\eqref{eq:xi_area_scaling}.
In the approximately adiabatic regime where
$1\ll\xi\ll L$,
the scaling function recovers the steady-state relation
$\xi\propto g^{-\nu}$.

To determine whether the critical correlation scale is the KZ freeze-out length, we set $g=0$ in Eq.~\eqref{eq:xi_area_scaling}, obtaining
\begin{equation}
\frac{\xi(0,V,L)}{L}
=
\mathcal K_3\!\left(VL^r\right),
\qquad
\mathcal K_3(x)\equiv\mathcal K_1(0,x).
\label{eq:xi_area_critical}
\end{equation}
In the conventional KZ argument, the freeze-out point is obtained by comparing the critical relaxation time
$\tau\propto|g|^{-z\nu}$
with the driving time scale
$|g|/V$
\citep{kibble1976,zurek1985,dziarmaga2010}.
The associated freeze-out correlation length scales as
\begin{equation}
\hat{\xi}\propto V^{-1/r},
\qquad
r=z+\frac{1}{\nu}.
\label{eq:xi_area_KZ}
\end{equation}
Accordingly, when the system size exceeds the driving-induced length scale, one expects
\begin{equation}
\mathcal K_3(VL^r)
\propto
(VL^r)^{-1/r}.
\end{equation}

Figure~\ref{fig:xi_area}(b1) shows the critical LE correlation length as a function of the driving rate, while Fig.~\ref{fig:xi_area}(b2) tests Eq.~\eqref{eq:xi_area_critical}. Over the power-law window studied here, we obtain
\begin{equation}
\mathcal K_3(VL^r)
\propto
(VL^r)^{-0.55(2)}.
\end{equation}
Using
$\nu=1.260(15)$ and $z=1$ gives
$
\frac{1}{r}=0.558(3).
$
The fitted exponent $0.55(2)$ therefore agrees with the KZ prediction within uncertainty, demonstrating that, for driving from the area-law phase, the critical LE correlation length is directly controlled by the KZ freeze-out scale
$\hat{\xi}\propto V^{-1/r}$.

This result also provides a direct spatial interpretation of the KZ behavior previously inferred from the entanglement entropy
\citep{wang2026_}.
If the critical entanglement entropy scales as
$S\propto\ln\xi$,
then substituting
$\xi\propto V^{-1/r}$
gives
\begin{equation}
S\propto-\frac{1}{r}\ln V.
\end{equation}
Thus, the logarithmic rate dependence of the entanglement entropy and the power-law rate dependence of the LE correlation length are two manifestations of the same underlying KZ length scale.

Because $\xi$ is extracted from the spatially averaged decay of LE, it characterizes a typical correlation scale. It does not, however, determine whether a small number of nonzero LE connections extend to distances much larger than $\xi$. We therefore next examine the connectivity $R$, which is explicitly sensitive to the farthest pair supporting nonzero LE.

%%%%%%%%%%%%%%%%%%%%%%%%%%%%%%%%%%%%%%%%%%%%%%%%%%%%

\subsection{Driven dynamics of the LE connectivity}

We prepare the system in an area-law steady state at $p_0=0.30$ and use the minus sign in Eq.~\eqref{eq:drive}, thereby decreasing the measurement probability at rate $V$. For a finite system, the initial connectivity $R$ need not vanish exactly, but its associated LE range remains subextensive and therefore
$R\to0$
in the thermodynamic limit
\citep{manna2026}.
As the system approaches criticality, nonzero LE develops over increasingly long distances and $R$ grows.

\begin{figure}[tbp]
\centering
\includegraphics[width=\linewidth,clip]{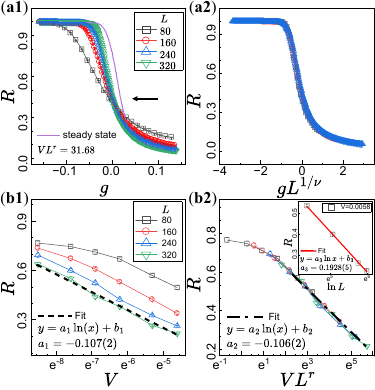}
\caption{
\textbf{Driven dynamics of the LE connectivity starting from an area-law steady state.}
The initial measurement probability is $p_0=0.30$.
(a1) $R$ as a function of $g=p-p_c$ for different system sizes at fixed $VL^r=31.68$. The purple solid curve denotes the corresponding steady-state result, and the arrow indicates the driving direction.
(a2) Data collapse obtained by plotting $R$ against $gL^{1/\nu}$.
(b1) Critical connectivity $R$ as a function of the driving rate $V$. The dashed line is a logarithmic fit to the $L=320$ data with slope
$a_1=-0.107(2)$.
(b2) The same data plotted against $VL^r$. The dash-dotted line is a logarithmic fit over the indicated large-$VL^r$ window with slope
$a_2=-0.106(2)$.
The inset shows the size dependence at fixed $V=0.0058$, with fitted slope
$a_3=-0.1928(5)$.
The horizontal axes in (b1) and (b2) are logarithmic.
}
\label{fig:driven1}
\end{figure}

We first fix
$VL^r=31.68$
and adjust $V$ with the system size. Equation~\eqref{eq:generalRG} then becomes
\begin{equation}
R(g,V,L)
=
\mathcal F_2(gL^{1/\nu}).
\label{eq:F_2}
\end{equation}
Figure~\ref{fig:driven1}(a1) shows the unscaled evolution of $R(g)$. At the beginning of the drive, the dynamic data remain close to the corresponding steady-state result. Upon entering the critical regime, the driven curves progressively depart from the instantaneous steady state. When plotted against $gL^{1/\nu}$, data for different sizes collapse onto a common curve
[Fig.~\ref{fig:driven1}(a2)],
showing that the connectivity is governed by the same FTS variables throughout the critical drive.

We next examine the rate dependence at criticality. Defining
\begin{equation}
\mathcal F_3(x)
\equiv
\mathcal F_1(0,x),
\end{equation}
we have
\begin{equation}
R(0,V,L)=\mathcal F_3(VL^r).
\end{equation}
Figure~\ref{fig:driven1}(b1) shows the critical connectivity as a function of $V$ for
$L=80,160,240,$ and $320$.
After rescaling the horizontal axis as $VL^r$, the data collapse onto a common curve
[Fig.~\ref{fig:driven1}(b2)],
confirming that $VL^r$ controls the critical connectivity.

Unlike the KZ power law of the LE correlation length, the critical connectivity displays an approximately logarithmic response over the relatively large-$VL^r$ window studied here. For the $L=320$ data in Fig.~\ref{fig:driven1}(b1), a fit to
\begin{equation}
R=a_1\ln V+b_1
\end{equation}
gives
$a_1=-0.107(2)$.
A fit to the rescaled data yields
$a_2=-0.106(2)$.
Thus, within this scaling window,
\begin{equation}
R(0,V,L)
=
\mathcal F_3(VL^r)
\simeq
a_2\ln(VL^r),
\qquad
a_2=-0.106(2).
\label{eq:areapc_func}
\end{equation}
At fixed $L$, the factor $L^r$ contributes only to the intercept, so fits against $\ln V$ and $\ln(VL^r)$ must have the same slope. The agreement between $a_1$ and $a_2$ is consistent with this expectation.

Equation~\eqref{eq:areapc_func} also predicts that, at fixed $V$, the slope of $R$ versus $\ln L$ should be $a_2r$. The inset of Fig.~\ref{fig:driven1}(b2) shows the size dependence at
$V=0.0058$,
for which the fitted slope is
\begin{equation}
a_3=-0.1928(5).
\end{equation}
Using $a_2=-0.106(2)$, $z=1$, and $\nu=1.260(15)$ gives
\begin{equation}
a_2r=-0.190(4),
\end{equation}
in agreement with $a_3$ within uncertainty. The rate and size dependences at criticality are therefore consistently described by a single function
$\mathcal F_3(VL^r)$.
Because
$0\leq R\leq1$,
however, the logarithmic form in Eq.~\eqref{eq:areapc_func} can only describe the finite scaling window explored here and must not be extrapolated to
$VL^r\to\infty$.

Taken together, the correlation length and connectivity provide a more complete picture of the buildup of long-range LE during a drive from the area-law phase. The correlation length shows directly that the typical spatial scale generated by the drive follows the KZ freeze-out law
$\xi\propto V^{-1/r}$.
The connectivity, by contrast, characterizes how the farthest nonzero LE connections extend across the system. Although the two observables share the same FTS variables, their critical rate dependences are qualitatively different: the lengthlike observable $\xi$ exhibits the KZ power law, whereas the bounded and dimensionless extremal observable $R$ displays an approximately logarithmic response over the accessible scaling window. Thus, the KZ scale sets the characteristic spatial scale generated by the drive, while the response of a particular LE observable to that scale depends on its own statistical and physical character.

%%%%%%%%%%%%%%%%%%%%%%%%%%%%%%%%%%%%%%%%%%%%%%%%%%%%%%%%%%%%%%%%%%%%

\section{Driven Critical Dynamics from the Volume-Law Phase}
\label{sec:driven_volume}

We now turn to the qualitatively different case of a volume-law initial state. The system is prepared in a volume-law steady state, and the measurement probability is subsequently increased using the plus sign in Eq.~\eqref{eq:drive}. This protocol allows us to examine how initially macroscopic LE connectivity is progressively destroyed as the system approaches and crosses the MIPT.

%%%%%%%%%%%%%%%%%%%%%%%%%%%%%%%%%%%%%%%%%%%%%%%%%%%%

\subsection{Driven dynamics of the LE connectivity}

The initial volume-law state already contains LE over macroscopic distances, so that
$R=\mathcal O(1)$
\citep{manna2026}.
As the measurement probability increases, the preexisting long-range connectivity is progressively eroded. The dynamics therefore probes the survival and eventual destruction of an initially system-spanning LE structure, in contrast to its buildup from the area-law side.

\begin{figure}[tbp]
\centering
\includegraphics[width=\linewidth,clip]{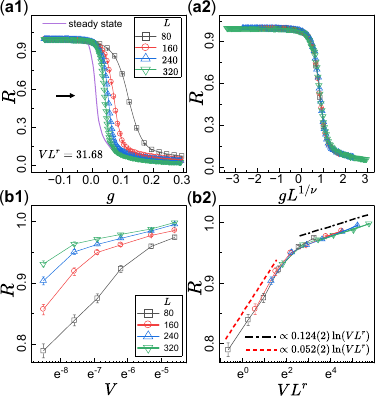}
\caption{
\textbf{Driven dynamics of the LE connectivity starting from a volume-law steady state.}
The initial measurement probability is $p_0=0$.
(a1) Connectivity $R$ as a function of $g=p-p_c$ for different system sizes at fixed $VL^r=31.68$. The purple solid curve shows the steady-state connectivity for $L=320$. At the beginning of the drive, the dynamic trajectory remains close to the steady-state curve and subsequently departs from it upon entering the critical regime. The arrow indicates the driving direction.
(a2) Data collapse obtained by plotting $R$ against $gL^{1/\nu}$.
(b1) Critical connectivity at $g=0$ as a function of the driving rate $V$.
(b2) Collapse obtained by plotting the critical data against $VL^r$. Two approximate logarithmic regimes are observed over the accessible scaling window. The black dash-dotted and red dashed lines denote fits in the larger- and smaller-$VL^r$ regimes, respectively,
$R\simeq0.124(2)\ln(VL^r)$
and
$R\simeq0.052(2)\ln(VL^r)$.
}
\label{fig:driven_volume}
\end{figure}

We again use the scaling form in Eq.~\eqref{eq:generalRG}, while allowing the scaling function to depend on the initial phase. At fixed $VL^r$, the curves of $R(g)$ for different system sizes collapse well when plotted against $gL^{1/\nu}$
[Fig.~\ref{fig:driven_volume}(a1) and (a2)],
demonstrating that the same FTS variables govern the volume-law-side drive.

At the critical point, we denote the corresponding single-variable scaling function by
\begin{equation}
R(0,V,L)
=
\mathcal F_4(VL^r).
\end{equation}
The unscaled data are shown in Fig.~\ref{fig:driven_volume}(b1).
When plotted as a function of the scaling variable
$x=VL^r$,
the data for different system sizes again collapse onto a common curve
[Fig.~\ref{fig:driven_volume}(b2)].

Within the accessible range of $x$, the collapsed curve exhibits two approximate logarithmic regimes with different slopes. For the larger-$x$ regime, we find
\begin{equation}
R
\simeq
0.124(2)\ln(VL^r),
\qquad
\label{eq:highVLr}
\end{equation}
whereas in the smaller-$x$ regime,
\begin{equation}
R
\simeq
0.052(2)\ln(VL^r),
\qquad
\label{eq:lowVLr}
\end{equation}
Both slopes are positive: increasing $VL^r$ is associated with a larger residual connectivity at the critical point. At fixed system size, this trend is physically consistent with a faster drive leaving less time for measurements to destroy the long-range connectivity inherited from the volume-law initial state. Because the scaling variable combines $V$ and $L$, however, the data collapse by itself should not be interpreted as independent evidence that increasing the system size ``protects'' the connectivity.

We emphasize that Eqs.~\eqref{eq:highVLr} and \eqref{eq:lowVLr} describe finite scaling windows. Since $R$ is bounded between zero and one, neither logarithmic form can represent an unrestricted asymptotic law. The present data therefore establish two distinct approximate logarithmic regimes, but do not by themselves determine whether their crossover constitutes a separate universal asymptotic structure.

During the early stage of the volume-law-side drive, the connectivity can remain close to its instantaneous steady-state value before departing from it upon entering the critical region. This behavior phenomenologically resembles an adiabatic--impulse crossover. Such a resemblance, however, should not be interpreted as direct evidence that the conventional KZ mechanism governs $R$. The connectivity is normalized by the system size and is a bounded, dimensionless extremal observable rather than a correlation length. Consequently, its critical response cannot be identified directly with the KZ freeze-out length.

This distinction is particularly important in view of the entanglement-entropy dynamics. For driving from the volume-law phase, Ref.~\citep{wang2026_} showed that the conventional KZ adiabatic--impulse scenario breaks down: the system instead evolves through a rate-dependent quasi-steady regime, even though a unified FTS description remains valid. Our results demonstrate that the appearance of a steady-state-like stage can depend strongly on the observable being considered. More generally, FTS may remain valid even when a direct KZ interpretation of a particular observable is unavailable.

The contrast between the two driving directions is also evident at criticality. Starting from the area-law phase, $R$ decreases approximately as
$a_2\ln(VL^r)$
with $a_2<0$ over the investigated window, whereas starting from the volume-law phase it increases with $VL^r$ and displays two positive logarithmic slopes. The common scaling variables therefore coexist with strongly initial-state-dependent scaling functions.

%%%%%%%%%%%%%%%%%%%%%%%%%%%%%%%%%%%%%%%%%%%%%%%%%%%%

\subsection{Reference-qubit  probes}
\label{subsec:ancilla_driven}

The preceding analysis focuses on spatial connectivity within the many-body system. Reference qubits provide a complementary means of tracking the survival and purification of quantum information
\citep{gullans2020b,choi2020,noel2022}.
Recent work used LE between a reference qubit and the system to distinguish the two MIPT phases and proposed a two-reference-qubit concurrence as a few-body readout of the transition
\citep{manna2026}.
Here we investigate the driven dynamics of related reference-qubit probes.

We first prepare a Bell pair between a reference qubit $r_1$ and the central qubit of the system. We then evolve only the system with a random Clifford circuit at $p=0$ for a sufficiently long preparation stage, thereby encoding the information initially stored in $r_1$ into the volume-law many-body state. After this preparation, the driven protocol begins at $p_0=0$, and the measurement probability is increased linearly according to the plus sign in Eq.~\eqref{eq:drive}. The reference qubit itself does not participate in the subsequent monitored circuit.

We define the single-reference LE probe as
\begin{equation}
\mathrm{LE}_{\rm ref}
=
\left\langle
\max_{i\in\mathcal S}
\mathrm{LE}_{i,r_1}
\right\rangle,
\label{eq:LEref}
\end{equation}
where $\mathcal S$ denotes the set of system qubits and the brackets denote an average over circuit realizations and measurement records. For a conditional pure stabilizer trajectory, the quantity inside the average takes only the values $0$ or $1$. The value $1$ indicates that $r_1$ remains entangled with the system and can be connected to at least one system qubit by localizing the entanglement, whereas $0$ indicates that $r_1$ has been purified and disentangled from the system. Thus,
$\mathrm{LE}_{\rm ref}$
is the survival probability of the reference-qubit entanglement.

To restrict the final quantum readout to reference qubits only, we introduce a second reference qubit $r_2$ initialized in
$\lvert0\rangle$.
Inspired by the two-reference-qubit construction of Ref.~\citep{manna2026}, we employ a randomized Clifford readout variant in which a uniformly random two-qubit Clifford gate is applied to
$r_1r_2$
at the readout stage. We then calculate the concurrence of the reduced two-reference-qubit state. We denote by
$C(r_1,r_2)$
the concurrence averaged over circuit realizations, measurement records, and random readout gates.

If $r_1$ remains entangled with the system in a pure stabilizer trajectory, its reduced state is maximally mixed. The two-reference input state is then a rank-two stabilizer state, and a two-qubit Clifford transformation maps it to another separable rank-two stabilizer state. Consequently, the concurrence remains zero.

If $r_1$ has been purified, both references are initially in a pure stabilizer product state before the readout gate. A uniformly random two-qubit Clifford distributes this state uniformly over the $60$ pure two-qubit stabilizer states, of which $36$ are product states and $24$ are maximally entangled states. The average concurrence conditioned on purification is therefore
\begin{equation}
q=\frac{24}{60}=0.4.
\end{equation}
We consequently define the normalized averaged concurrence
\begin{equation}
\widetilde C(r_1,r_2)
\equiv
\frac{C(r_1,r_2)}{q}
=
1-\mathrm{LE}_{\rm ref},
\qquad
q=0.4.
\label{eq:ref_relation}
\end{equation}
Thus
$0\leq\widetilde C\leq1$,
and the two observables provide complementary measures of reference-information survival and purification. The normalization in Eq.~\eqref{eq:ref_relation} refers to the concurrence after averaging over the randomized readout gate; it is not a normalization of the concurrence obtained from an individual readout gate.

For the encoded initial state described above, we test a driven scaling form with the same variables as Eq.~\eqref{eq:generalRG},
\begin{equation}
\mathrm{LE}_{\rm ref}(g,V,L)
=
\mathcal Q_1
\left(
gL^{1/\nu},
VL^r
\right).
\label{eq:ancilla}
\end{equation}
No additional power of $L$ is included as a prefactor; the validity of this zero scaling dimension is tested directly by the numerical data collapse. The normalized two-reference concurrence correspondingly obeys
\begin{equation}
\widetilde C(r_1,r_2;g,V,L)
=
\mathcal Q_2
\left(
gL^{1/\nu},
VL^r
\right).
\label{eq:ancilla_C_drive}
\end{equation}
Equation~\eqref{eq:ref_relation} implies
\begin{equation}
\mathcal Q_2(x,y)
=
1-\mathcal Q_1(x,y).
\end{equation}
The two probes therefore share the same scaling variables while evolving in opposite directions.

\begin{figure}[tbp]
\centering
\includegraphics[width=\linewidth,clip]{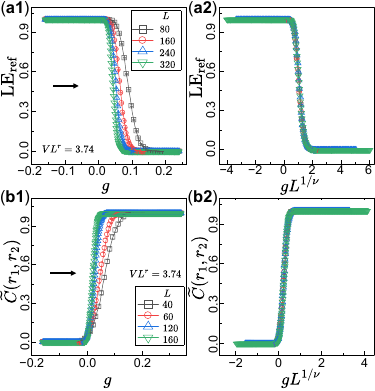}
\caption{
\textbf{Driven dynamics of reference-qubit probes.}
The scaling variable is fixed at $VL^r=3.74$.
(a1) Single-reference localizable entanglement
$\mathrm{LE}_{\rm ref}$
as a function of $g=p-p_c$ for different system sizes. The arrow indicates the driving direction.
(a2) The same data plotted against $gL^{1/\nu}$.
(b1) Normalized averaged concurrence
$\widetilde C(r_1,r_2)$
of the two reference qubits as a function of $g$.
(b2) Corresponding rescaled data.
Here
$\widetilde C=C/0.4$
and
$\widetilde C=1-\mathrm{LE}_{\rm ref}$,
so that the saturation value of the normalized concurrence is unity.
}
\label{fig:driven3}
\end{figure}

In the numerical analysis, we use
$L=40$ and $V=0.005$
as a reference point and adjust the driving rate for other system sizes so that
$VL^r=3.74$
remains fixed. The two observables should then depend only on
$gL^{1/\nu}$.
As shown in Fig.~\ref{fig:driven3}(a1),
$\mathrm{LE}_{\rm ref}$
decreases as the measurement probability is increased, reflecting the progressive loss of entanglement between the reference qubit and the system. After rescaling the horizontal axis by
$gL^{1/\nu}$,
the data for different system sizes collapse well in the critical region
[Fig.~\ref{fig:driven3}(a2)],
supporting Eq.~\eqref{eq:ancilla}.

Correspondingly,
$\widetilde C$
increases during the drive and approaches unity
[Fig.~\ref{fig:driven3}(b1)].
Its rescaled curves likewise collapse
[Fig.~\ref{fig:driven3}(b2)],
consistent with Eq.~\eqref{eq:ancilla_C_drive}.
The reference-qubit probes therefore obey the same finite-rate scaling variables as the internal LE connectivity, while encoding complementary information about reference-information survival and purification. Importantly, the two-reference protocol restricts the final quantum-state readout to only two qubits.

%%%%%%%%%%%%%%%%%%%%%%%%%%%%%%%%%%%%%%%%%%%%%%%%%%%%%%%%%%%%%%%%%%%%

\section{Discussion}
\label{sec:discussion}

Our results highlight distinct roles played by the LE correlation length, LE connectivity, and entanglement entropy in the driven dynamics of MIPTs. A first important point is that the exponential LE correlation length has a clear intrinsic meaning only on the area-law side of the transition. There, LE decays exponentially with distance and $\xi$ defines a finite characteristic length, allowing the KZ freeze-out scale to be tested directly. The logarithmic rate dependence of the entanglement entropy can then be understood as an indirect manifestation of the same length scale. In the volume-law phase, however, LE approaches a nonzero long-distance plateau rather than decaying exponentially. Fitting such behavior to
$e^{-\ell/\xi}$
would yield an effectively divergent scale controlled by the finite system and fitting window rather than a finite intrinsic correlation length. The exponential definition of $\xi$ is therefore not an appropriate starting point for volume-law-side driven dynamics.

The operational interpretation of LE also makes the present problem different from a comparison of entanglement magnitudes alone. Barasiński \textit{et al.} showed that localizable concurrence provides a necessary entanglement resource for controlled quantum teleportation
\citep{barasinski2018}.
From this viewpoint, monitored dynamics changes not only the amount of entanglement but also the ability to establish a long-distance quantum channel by performing local measurements on other nodes. Outside the ideal stabilizer setting, however, the mere existence of nonzero LE does not by itself specify the practical teleportation fidelity, success probability, or experimental overhead. A potentially useful generalization would therefore replace the farthest pair with nonzero LE by the farthest pair whose localizable resource exceeds a prescribed threshold, together with a specified confidence level for its experimental estimation. Whether such thresholded connectivity measures share the same critical point and exponents, or introduce additional crossover scales, is an interesting question for connecting critical connectivity with communication performance.

The operational character of LE also suggests experimental routes. MIPTs have already been investigated in trapped-ion and superconducting platforms
\citep{noel2022,koh2023,hoke2023},
while trajectory conditioning and postselection remain major experimental challenges. Existing approaches for reducing postselection overhead can depend strongly on the circuit architecture, available classical processing, and target observable
\citep{garratt2024,mcginley2024,feng2026}.
The two-reference construction converts information about LE redistribution into a few-body entanglement signal
\citep{manna2026},
and our results show that this signal already contains universal scaling information during a finite-rate drive, before the final steady state is reached. In principle, trajectory-conditioned machine-learning methods or dedicated decoders
\citep{dehghani2023}
could be combined with such reference-qubit probes to infer or correct the few-body signal using the complete measurement record. Whether this strategy substantially reduces the total sampling cost for nonlinear entanglement observables requires a quantitative analysis of decoding complexity, measurement statistics, and hardware noise. Finite-time protocols may nevertheless be advantageous experimentally because they can expose critical scaling in shorter circuits, thereby potentially reducing the accumulation of hardware errors associated with long steady-state preparation.

Finally, it is important to determine which of the observed features survive beyond the Clifford setting. Stabilizer structure makes LE connectivity efficiently computable in the present model
\citep{aaronson2004,dahlberg2020a,manna2026},
but it does not guarantee that the logarithmic connectivity response or the simple relation between the reference-qubit probes persists in generic circuits. Varying the local gate ensemble or considering long-range and all-to-all circuit architectures may help distinguish properties controlled by the critical fixed point from those tied to the geometry and stabilizer structure of the quantum communication network
\citep{sharma2022,bao2024}.
In all-to-all geometries, the largest spatial separation is no longer an appropriate observable; possible alternatives include the fraction of node pairs above a prescribed localizable-entanglement threshold or the teleportation capability between designated endpoints. Such generalizations may also provide routes toward defining meaningful intrinsic correlation scales on the volume-law side.

%%%%%%%%%%%%%%%%%%%%%%%%%%%%%%%%%%%%%%%%%%%%%%%%%%%%%%%%%%%%%%%%%%%%

\section{Conclusion}
\label{sec:summary}

We investigated the finite-rate critical dynamics of LE in $(1+1)$-dimensional monitored random Clifford circuits, using spatial correlations, geometric connectivity, and ancilla probes to characterize the MIPT. For ramps starting in the area-law steady state, the LE correlation length obeys FTS throughout the critical region. At the critical point, we find $\xi/L\propto(VL^r)^{-0.55(2)}$, consistent with the KZ prediction $-1/r=-0.558(3)$. The LE correlation length thus provides a direct spatial probe of the KZ freeze-out scale. The connectivity, defined as the maximum separation between qubits with nonzero LE divided by $L-1$, obeys FTS with the same scaling variables for ramps starting on either side of the transition, but its scaling function depends on the initial phase. Area-law ramps build up long-range connectivity, whereas volume-law ramps erode connectivity already present in the initial state. For volume-law ramps, the connectivity can initially remain close to its instantaneous steady-state value before departing from it near criticality, phenomenologically resembling an adiabatic–impulse crossover. However, because the connectivity is a bounded, dimensionless extreme-value statistic, its rate dependence does not directly measure the KZ freeze-out length. The single-ancilla LE and the normalized two-ancilla concurrence also exhibit scaling consistent with the variables $gL^{1/\nu}$ and $VL^r$. They respectively probe the survival of reference-system entanglement and the purification of the reference qubit, with $\widetilde C=1-\mathrm{LE}_{\rm ref}$. These results extend the study of driven MIPTs beyond bipartite entanglement entropy to operationally defined long-range entanglement. They show that a common FTS framework can describe observables with distinct rate responses and identify few-qubit probes of driven criticality that require readout only on the ancillas in the two-ancilla protocol.

%%%%%%%%%%%%%%%%%%%%%%%%%%%%%%%%%%%%%%%%%%%%%%%%%%%%%%%%%%%%%%%%%%%%
\section*{Acknowledgments}
W.W. thanks Prof. Shuai Yin of Sun Yat-sen University for helpful discussions. W.W. and S.Z. acknowledge support from the Guangdong Provincial Quantum Science Strategic Initiative (Grant Nos. GDZX2503001 and GDZX2403001) and the Shenzhen Science and Technology Program (Grant No. ZDYJ20251211120859002). J.L. acknowledges support from the National Natural Science Foundation of China (Grant Nos. 12222515 and 12075324), the Research Center for Magnetoelectric Physics of Guangdong Province (Grant No. 2024B0303390001), the Guangdong Provincial Key Laboratory of Magnetoelectric Physics and Devices (Grant No. 2022B1212010008), the Science and Technology Projects in Guangzhou City (Grant No. 2025A04J5408), and the Quantum Science and Technology–National Science and Technology Major Project (Grant No. 2025ZD0300400). L.-J.Z. acknowledges support from the National Natural Science Foundation of China (Grant No. 12274184).

\section*{ Data availability}
The data that support the findings of this article are openly available~\cite{Wang2026figshare}.

\let\oldaddcontentsline\addcontentsline% Store 
\renewcommand{\addcontentsline}[3]{}% Make \addcontentsline a no-op
\bibliography{ref.bib}
\let\addcontentsline\oldaddcontentsline% Restore \addcontentsline
\onecolumngrid

\end{document}